# Exponential decay of aftershocks following a strong earthquake: On the 10th anniversary of formulation of the inverse problem for aftershock dynamics

A.V. Guglielmi, O.D. Zotov

*Schmidt Institute of Physics of the Earth RAS, Moscow, Russia*

*guglielmi@mail.ru, ozotov@inbox.ru*

**Abstract**

The phenomenological theory of aftershocks is based on a postulate from which an equation for the evolution of aftershocks is derived. The concept of the source's proper time has been introduced into the theory. The proper time of a source differs significantly from astronomical time. Forward and inverse problems have been formulated for the aftershock evolution equation. The focus is on solving the inverse problem: calculating the deactivation coefficient of the source based on experimental data regarding aftershock activity. The effectiveness of a methodology based on solving the inverse problem is demonstrated through the study of two strong earthquakes. A logarithmic slowing and an irregularity in the flow of proper time relative to astronomical time have been detected. Exponential decay of aftershocks has been observed when using proper time as the temporal coordinate.

*Keywords*: seismology, earthquake physics, phenomenological theory, source proper time, deactivation coefficient, Tohoku earthquake.

## 1. Introduction

The method for investigating an earthquake source by solving the inverse problem of aftershock dynamics was proposed in [1, 2] and further developed in a series of theoretical and experimental studies [3– 20]. The idea behind the method is simple and is as follows. The source is viewed as a dynamic system, the state of which is described by a dimensionless phenomenological parameter termed the deactivation coefficient. The concept of the source's proper time is introduced. The postulate is adopted, which can be briefly stated as follows: The proper time of an earthquake source elapses significantly more slowly than astronomical time. A dynamic equation describing the evolution of aftershock activity is derived from the postulate. The inverse problem of aftershock dynamics is posed. Its essence lies in the need to calculate the source deactivation coefficient based on aftershock observation data.

The inverse problem method proved to be highly productive. Together with A.D. Zavyalov, we successfully employed the method to identify previously unknown properties and patterns of source relaxation following the main shock. In particular, it was found that aftershocks decay exponentially over the course of the source's proper time.

This paper is written to draw the attention of experimentalists to a new method for studying earthquakes. The inverse problem method is simple to use, and its potential is far from exhausted. In the paper, the method is presented concisely yet comprehensively, ranging from the initial postulate to the calculation formulas.

## 2. Inverse problem method

As a basis for an elementary dynamic theory of aftershocks, we shall adopt the following postulate: The moving average frequency of aftershocks, $n(t)$ is a smooth, slowly varying, and asymptotically decreasing function of time. The concept of frequency $n(t)$ is widely used in studies of aftershocks. The condition of slowness is necessary for this concept to have any meaningful significance. "Slowness" means that the relative change in the frequency of aftershocks is small compared to unity over an interval $T$, where $T = 1/n$ is the average time interval between two consecutive aftershocks. Mathematically, this is expressed by the strong inequality

$$n \gg \left| \frac{d}{dt} \ln n \right|. \tag{1}$$

Let us introduce a small parameter $\sigma$ such that $0 < \sigma \ll 1$. We rewrite (1) in the form

$$\frac{dn}{d\tau} + n^2 = 0, \quad \tau(t) = \int_0^t \sigma(t') dt'. \tag{2}$$

and treat (2) as an evolution equation for aftershocks. Let us call $\sigma$ the deactivation coefficient of a source. The deactivation coefficient describes the source as a dynamic system. We shall call the quantity $\tau$ the proper time of the source. Since $\sigma \ll 1$, the proper time of the source elapses significantly more slowly than astronomical time.

Let us perform a change of the dependent variable, $n \rightarrow T = 1/n$, and find the solution to the Cauchy problem for the evolution equation:

$$T(\tau) = T_0 + \tau . \tag{3}$$

Here, $T_0 = T(0)$ is the initial condition. We have derived a holistic law for the decay of aftershocks. Stated in words, our law is as follows: up to an arbitrary additive constant, the average waiting time for the next aftershock is equal to the proper time of the earthquake source.

If $\sigma = \text{const}$, then the decay law takes the form

$$T(t) = T_0 + \sigma t . \tag{4}$$

It is easy to verify that, up to notation, (4) coincides with the well-known classical Omori law [21]

$$n(t) = k / (c + t) . \tag{5}$$

Unlike the new law (3), Omori’s law (5) is not holistic. For Omori’s law to hold, a strict condition $\sigma = \text{const}$ must be met. Experience shows that this condition is indeed satisfied, but only during a specific, time-limited stage in the evolution of the source. It is natural to refer to this stage as the Omori epoch.

Omori established law (5) empirically [21]. Such, it would seem, is the historical reality. However, it is entirely reasonable to view the history of Omori’s discovery from a different perspective. In effect, by relying on empirical evidence, Omori intuitively hit upon the correct solution to a Cauchy problem for an evolution equation that contained a single phenomenological parameter $k = 1/\sigma = \text{const}$. This is the essence of the discovery of the first law of earthquake physics (5), which laid the foundation for the quantitative description of aftershocks. It is precisely this perspective on the history of a scientific discovery that led to a more flexible description using formula (3) [1, 2].

At this point in the narrative, it is appropriate to make a digression and clarify the concept of a "phenomenological theory." A theory is considered phenomenological if the parameters it contains cannot be derived from the fundamental laws of physics. The aftershock theory we have presented includes a deactivation coefficient as a parameter. Attempts to estimate the value of this coefficient based on general physical principles have proven unsuccessful. Our theory is phenomenological, which means that the deactivation coefficient must be determined experimentally. Without this, the law governing the evolution of aftershocks (3) is of no use. We found a sensible way out of this difficult situation as follows. We shifted our focus from the decay of aftershocks to the dynamics of the source, and set ourselves the task of determining the deactivation coefficient based on aftershock observation data.

Let us rewrite equation (2) as

$$\frac{dn}{dt} + \sigma n^2 = 0. \tag{6}$$

Let us assume that the function $n(t)$ is known from observations. In this case, the formal solution to the inverse problem is straightforward: $\sigma = dT/dt$. It is well known that, in practice, solving inverse problems is typically unstable and requires regularization. In our specific case, this regularization amounts to an optimal smoothing of the original function. Consequently, the solution to the inverse problem takes the form

$$\sigma(t) = \frac{d}{dt}\left\langle T(t) \right\rangle. \tag{7}$$

Here, the angle brackets indicate the need for optimal smoothing of the function $T(t)$.

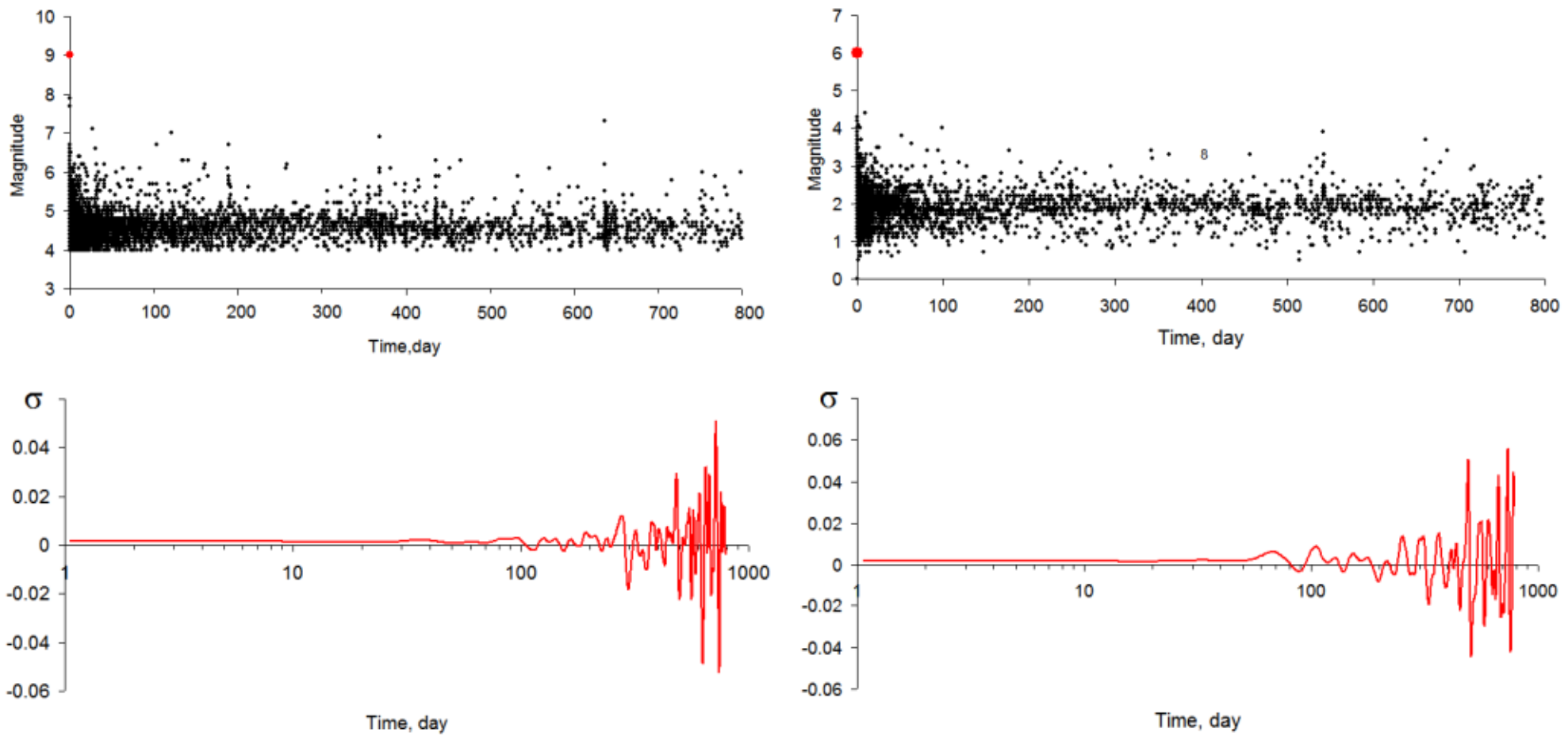

**Fig. 1**. Two examples of solving the inverse problem for aftershock dynamics. The first (second) panel shows the daily variation in the magnitude of aftershocks following the Tohoku earthquake in Japan (an earthquake in Southern California), with mainshock magnitudes of M = 9 (M = 6). The two bottom panels present the corresponding solutions to the inverse problem.

Figure 1 demonstrates the inverse problem method in action. For this illustration, we have selected two earthquakes that differ significantly in the magnitude of their main shocks. The first panel shows the Tohoku earthquake, which occurred on March 11, 2011, at 05:46:24, with a main shock magnitude of M=9.1. The second panel shows an earthquake in Southern California, which occurred on July 8, 1986, at 09:20:44, with a main shock magnitude of M=6.0. The graphs are based on data from the global USGS/NEIC catalog (https://earthquake.usgs.gov) and the Southern California regional catalog (https://www.scec.org). In the 800 days following the main shocks, there were 5,988 and 4,344 aftershocks, respectively. The third and fourth panels present the results of calculating deactivation coefficients for the Tohoku earthquake and the Southern California earthquake, respectively.

We observe that in both cases, there are two stages of source relaxation. In the first stage, $\sigma$ = const (the Omori epoch). The dynamics of the source are entirely predictable. In the second stage, the deactivation coefficient varies in a chaotic manner, and the dynamics of the source are unpredictable.

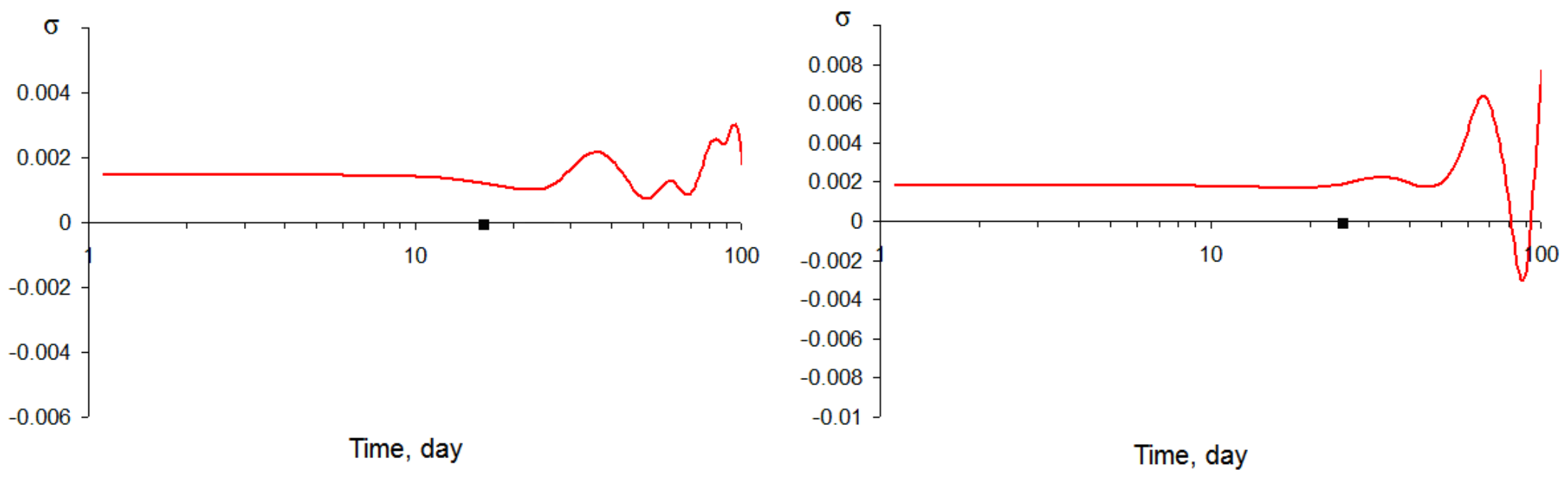

**Fig. 2**. Time dependence of the deactivation coefficient during the first 100 days following the main shock for M=9 (on the left) and M=6 (on the right). The end of the Omori epoch is marked by a black square on the horizontal axes.

In Figure 2, the transition from the first stage of relaxation to the second is more clearly visible. The Omori epoch lasted approximately 15 days (Tohoku) and 25 days (Southern California). The corresponding deactivation coefficients are $\sigma = 0.0014$ and $\sigma = 0.0019$, respectively.

A two-stage relaxation process for the source region was observed in every single case we analyzed. The duration of the Omori phase varied from case to case, ranging from a week to a month or longer. The deactivation coefficient for the source region consistently decreased as the magnitude of the main shock increased.

## 3. Exponential relaxation of earthquake source

A testable hypothesis is an important element of knowledge. Let us formulate a hypothesis that might seem implausible; however, we will prove it and confirm it through an experiment. The hypothesis is that aftershock activity decays exponentially over the course of the source's proper time.

First of all, let us note that the procedure for measuring proper time is, generally speaking, ambiguous. Let us introduce a function $x(t)$ that relates the dimensionless proper time $x$ to the astronomical time $t$ as follows. (The symbol $x$ is derived from the word χρόνος.) Let us number the aftershocks using the sequence of natural numbers $i$ = 1, 2, 3, ..., N. We define the onset time $t_i$ for each aftershock. Let us plot the points $(i, t_i)$ on the $(x, t)$ coordinate plane. We shall consider a smooth function $t(x)$ that approximates these points as a synchronization function in the $x$-representation of the proper time over the interval $1 \le x \le N$. The synchronization function exists by construction. The inverse function $x(t)$ also exists, by virtue of the irreversibility of time.

It is quite obvious that

$$T(x) = \frac{d}{dx} t(x). \qquad (8)$$

The evolution of aftershocks in the $x$-representation is described by a first-order linear differential equation

$$\frac{dn}{dx} + \sigma n = 0. \qquad \text{ë}(9)$$

The solution to the Cauchy problem has the form

$$n(x) = n_1 \exp\left[-\int_1^x \sigma(x')dx'\right]. \tag{10}$$

Thus, aftershocks decay exponentially over the course of proper time. The deactivation coefficient has taken on the meaning of a decay decrement for the aftershock activity of the source.

The solution to the inverse problem is given by formula

$$\sigma(x) = \frac{d}{dx}\left\langle \ln T(x) \right\rangle. \tag{11}$$

Here, the function $T(x)$ is calculated from the synchronization function using formula (8).

It is easy to verify that, for $x = i$, the values of $T(x) = t(x) - t(x-1)$ in the Omori era form an increasing geometric progression:

$$T(x) = \frac{T(x-1)}{1-\sigma}, \; x \geq 3. \tag{12}$$

From this, taking (4) into account, it follows that $t(x)$ increases exponentially with the passage of proper time.

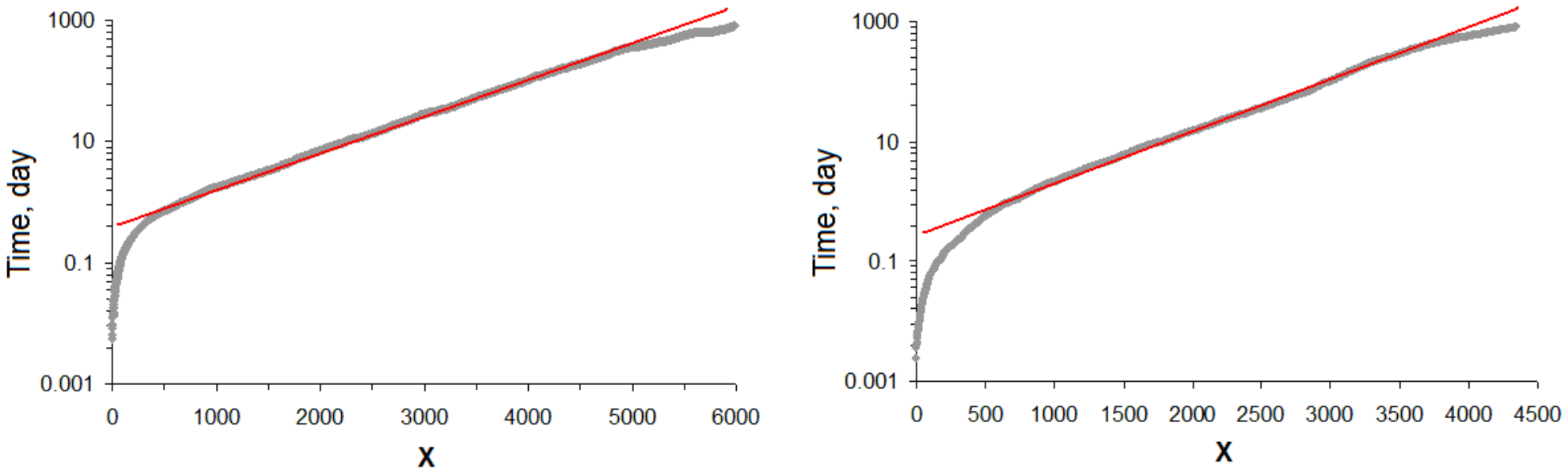

**Fig. 3**. Examples of the distribution of aftershock onset times in the (x, t) coordinate plane. The distribution for an earthquake in Japan is shown on the left, and that for an earthquake in Southern California on the right (see text).

Figure 3 shows the distributions of experimental points on the $(x, t)$ coordinate plane for the two events we described in the previous section. The red lines approximate the data points for the interval from the 800th to the 5000th aftershock for the earthquake in Japan, and from the 700th to the 3500th aftershock for the earthquake in Southern California. These lines represent synchronization functions that can be used to calculate deactivation coefficients for the specified intervals of proper time. The calculation results proved satisfactory: $\sigma = 0.0014$ (Japan) and $\sigma = 0.0019$ (Southern California). Identical values for the deactivation coefficients were obtained during the Omori epoch using formula (7).

## 4. Discussion and conclusion

The inverse problem method enriches the traditional methodology for studying aftershocks, which was proposed by Omori [21] and successfully developed in numerous experimental and theoretical studies (see, for example, [22–39]). Let us consider a representative example.

We will examine how one might empirically determine when aftershocks end and the source transitions into a state of background seismicity? Phenomenological theory points to a specific characteristic of background seismicity: when averaged over fluctuations, the deactivation coefficient is equal to zero.

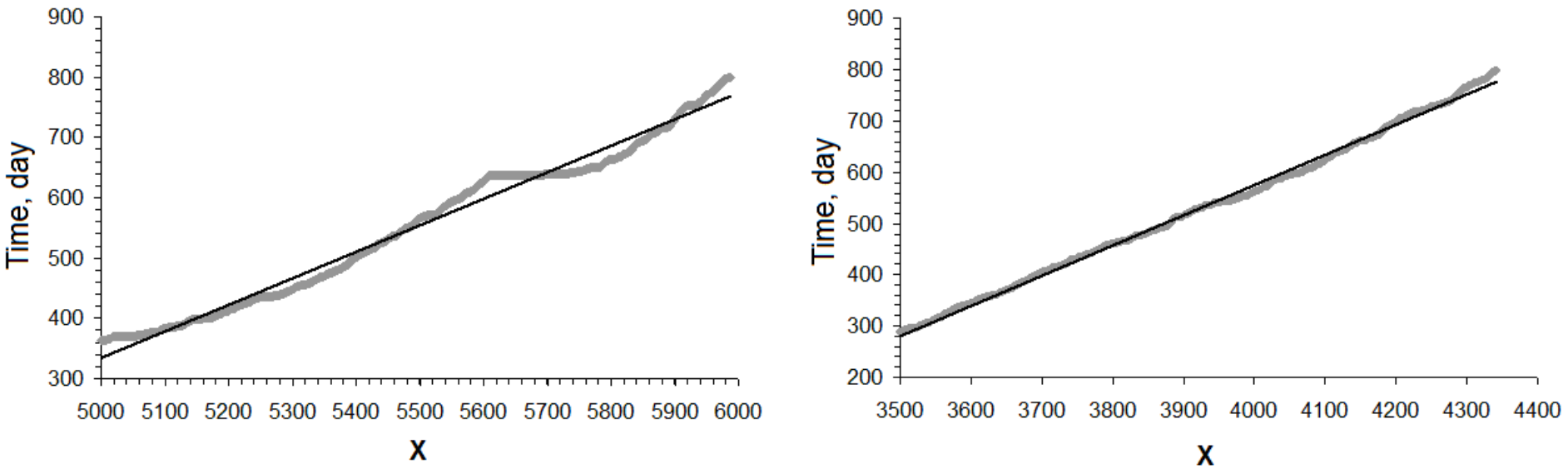

**Fig. 4**. Fragments of the synchronization functions presumably demonstrating bakground seismicity.

We will briefly discuss the transition from aftershocks to background seismicity, using as examples the earthquakes in Japan and Southern California that we have already examined above. Figure 3 shows that the synchronization function deviates downward from a straight line at $x > 5000$ in one case, and at $x > 3500$ in another. This occurs on the 360th day and the 290th day after the main shocks. Figure 4 clearly shows that we have indeed captured the transition to the background regime. In fact, it follows from (11) that $\sigma = 0$ in both cases.

In conclusion, we present a table comparing two mutually complementary approaches to the problem of aftershocks:

| Classical approach | Alternative approach |
| --- | --- |
| Object of research | |
| Source | Source |
| Subject of research | |
| Decay of aftershocks | Dynamics of the source |
| Research method | |
| Empirical | Deductive |
| Mathematical problem | |
| Forward problem | Inverse problem |

*Acknowledgments*. The phenomenological theory of aftershocks was developed and applied in practice through a long-standing collaboration with A.D. Zavyalov. We express our deepest gratitude to them. We sincerely thank F.Z. Feygin and A.S. Potapov for their interest in the work and their support. We thank colleagues at the US Geological Survey for lending us their earthquake catalogs USGS/NEIC for use. We are grateful to the compilers of the earthquakes catalogs of Southern California (https://scedc.caltech.edu), data from which were used in our study. This work was supported by the Ministry of Science and Higher Education of the Russian Federation within the framework of the state assignment of the O.Yu. Schmidt Institute of Physics of the Earth of the Russian Academy of Sciences.